\documentclass[12pt,a4paper]{article}
\usepackage[T1]{fontenc}
\usepackage[utf8]{inputenc}
\usepackage{palatino}
\usepackage[margin=2.5cm]{geometry}
\usepackage{amsmath,amssymb,amsfonts,amsthm,bm}
\usepackage{graphicx}
\usepackage[dvipsnames]{xcolor}
\usepackage{soul}
\usepackage{setspace}
\usepackage[mathlines]{lineno}
\usepackage[hidelinks,bookmarksnumbered,breaklinks]{hyperref}
\usepackage[backend=biber,style=phys,sorting=none,url=false,eprint=false,maxcitenames=2,maxbibnames=10,abbreviate=false]{biblatex}
\usepackage[capitalise,nameinlink]{cleveref}
\usepackage[font=small,labelfont=bf]{caption}
\usepackage{float}

\graphicspath{{./}}
\AtEveryBibitem{\clearlist{language}}  

\begin{document}

\title{Voluntary social confinement in disease spreading: multiple waves and optimal timing of non-pharmaceutical interventions}
\author{\parbox{\dimexpr\textwidth-2em\relax}{\centering
Felipe Maresca Urioste$^{1,2,3}$, Hector Romero$^{1,2}$, Federico Vazquez$^{3}$\\[4pt]
{\small $^{1}$Laboratorio de Genómica Evolutiva, Facultad de Ciencias, Universidad de la República;\quad $^{2}$Centro Interdisciplinario de Ciencia de Datos y Aprendizaje Automático (CICADA);\quad $^{3}$Instituto de Cálculo, FCEN, Universidad de Buenos Aires and CONICET, C1428EGA Buenos Aires, Argentina}\\[2pt]
{\small Corresponding author: felipe.maresca@fcien.edu.uy}}}
\date{}
\maketitle

\begin{abstract}
\emergencystretch=3em

Non-pharmaceutical interventions (NPIs) based on voluntary behavioural changes, such as mass-media campaigns, do not operate like the abrupt lockdowns typically assumed in optimal-control studies. Instead, compliance builds up gradually and wanes. We study a Susceptible-Infected-Recovered-Confined model in which susceptibles flow in and out of a confined compartment, where they are protected from infection. We consider both a constant confinement rate and one proportional to the disease prevalence. Using a quasi-steady-state approximation, we map the dynamics onto an effective SIR model that accurately describes the dynamics in the limits of fast and slow confinement. However, discrepancies arise in the intermediate regime, where the final epidemic size exhibits damped oscillations as a function of confinement intensity. These oscillations are associated with epidemic resurgences, occurring when the return of confined individuals drives the effective reproduction number above one. We also investigate the optimal timing of finite-duration interventions. The optimal start time occurs shortly before the infection peak, preventing a secondary outbreak after the campaign ends. When interventions are initiated too early, stronger campaigns can lead to larger epidemics. These findings highlight the importance of accounting for gradual compliance and intervention fatigue when designing and timing voluntary NPIs.

\end{abstract}

\section{Introduction}
Infectious disease has been a burden on human life since the dawn of humankind, with effects on health as well as economic, social and political impacts. Together with medical treatment, modification of behaviour has been for centuries a response to epidemic bursts.
Over the past two decades, the inclusion of behaviour in disease modelling has become an active area of research \cite{funk_spread_2009,funk_endemic_2010,funk_nine_2015, manfredi_modeling_2013, verelst_behavioural_2016, velasquez-rojas_interacting_2017, da_silva_epidemic_2019, velasquez-rojas_disease_2020, reitenbach_coupled_2025}, and the COVID-19 pandemic proved the crucial importance of understanding the interplay between disease transmission dynamics and the behavioural responses they trigger. Lacking pharmaceutical interventions, policymakers are forced to rely on non-pharmaceutical interventions (NPIs) grounded in individual behaviour (particularly, but not exclusively, social distancing, quarantines and lockdowns) as the most effective tools to mitigate the spread of the disease. Policymakers can choose to either strictly enforce this kind of intervention (e.g., school or business closures, curfews), or take a more voluntary, softly enforced approach (e.g., media campaigns).

Within this context,  a growing body of theoretical work has incorporated endogenous behavioural responses into epidemic dynamics, recognising that individuals modify their contact patterns in reaction to the perceived severity of an outbreak. When behavioural switching is driven by imitation dynamics and coupled to an SIR model, the resulting feedback between disease prevalence and contact reduction can generate multiple epidemic waves and asymmetric wave shapes within a single outbreak \cite{poletti_spontaneous_2009}. The nature of the information driving behavioural change (whether local or global, prevalence-based or belief-based) has been shown to qualitatively alter the epidemic outcome, with global prevalence-based information being the most common assumption in models of mass media driven responses \cite{funk_endemic_2010}. Perhaps the closest precedent to the present work is the framework of Perra et al. (2011)~\cite{perra_towards_2011}, who introduce an explicit ``fear" compartment $S_F$ into the susceptible class: individuals in $S_F$ reduce their transmissibility by a factor $r_b < 1$ but remain in circulation, and the spread of fear is driven by prevalence based information (local or global) or by belief-based contagion. This model yields a rich phase space that includes multiple infection peaks, tipping points, and a collective memory of the disease that persists after the epidemic dies out. Crucially, however, the exit from $S_F$ in their framework is itself a contact-mediated process: fearful individuals ``normalise" upon interacting with susceptible or recovered agents. This mechanism captures social relaxation but does not account for the  individual-level erosion of adherence over time, also referred to as pandemic fatigue, that has been widely documented as a driver of declining compliance with NPIs \cite{who_pandemic_fatigue_2020, lilleholt_development_2023}. Similar model structures were proposed by Mummert \& Weiss (2013) \cite{mummert_get_2013} and  Glaubitz \& Fu (2020)\cite{glaubitz_oscillatory_2020}, but in \cite{mummert_get_2013} their analysis also excludes the decline in compliance, and they do not report multiple peaks or tipping points, while in the case of \cite{glaubitz_oscillatory_2020} the social dynamics followed a game theoretical framework using replicator dynamics. In a similar line, continuous opinion dynamics coupled to an SIS model lead to a behaviourally reduced reproduction number that depends on the mean level of effort in the population \cite{giambiagi_ferrari_coupling_2021}, while fatality-driven awareness can shift epidemic curves away from symmetric peaks towards plateaus and lag-driven oscillations~\cite{weitz_awareness-driven_2020}. In all these models, behavioural change is mediated by transition rates between behavioural states rather than by instantaneous parameter switches, and the feedback between disease prevalence and behavioural response is explicit. This literature has focused primarily on the qualitative dynamics of the coupled system (e.g., multiple waves, phase transitions, asymmetric peaks), while neglecting other important aspects, such as the timing of interventions that, due to their inherent social and economic costs, last for a finite duration. 

In parallel, a complementary line of work has addressed the optimal timing of NPIs within compartmental models. In SIR-type models, when the objective is to minimise the total number of ever-infected individuals under a finite intervention window, the optimal policy typically takes a bang-bang form \cite{ketcheson_optimal_2021, balderrama_optimal_2022, balderrama_optimal_2024}. This means that no intervention is imposed until a well-chosen switching time, at which point a strict quarantine is implemented and maintained for a maximum allowed duration $\tau$, and then lifted. This structure persists even when a realistic upper bound is imposed on the duration of the strictest quarantine, although the optimal start time then depends non-trivially on the initial susceptible fraction and the available budget of intervention days \cite{balderrama_optimal_2022}. Similarly, for a temporary quarantine modelled as an abrupt reduction of the infection rate, the optimal onset lies slightly before the herd-immunity threshold, i.e., the infection peak, and is advanced as the quarantine duration increases \cite{atias_optimal_2025}. When the cost of reducing transmission is linear, only the most extreme policies are used at any point in time, and the search for an optimum reduces to choosing two switching times \cite{kruse_optimal_2020}. Related formulations have incorporated explicit hospital-capacity constraints, showing that the cost-minimising strategy under such restrictions is to maintain the effective reproduction number at unity throughout the mitigation phase \cite{balderrama_optimal_2024,godara_control_2021, morris_optimal_2021}, or that the optimal isolation rate becomes proportional to the ratio of isolated to infected individuals once capacity is reached \cite{zhou_optimal_2013}. A common feature of all these works is that the control acts as an instantaneous exogenous reduction of the transmission rate $\beta(t)$ or, equivalently, of the effective reproduction number $R_{\mbox{\tiny eff}}(t)$, implicitly assuming perfect and immediate compliance by the entire population.

In this article we study a Susceptible-Infected-Recovered-Confined (SIRC) model, a minimal extension of the classical SIR framework that incorporates confinement as an explicit compartment, and analyse it under two regimes: i) a spontaneous constant confinement rate, and ii) a confinement rate proportional to disease prevalence. Both of these scenarios correspond to softly enforced or voluntary NPIs, as individuals transition to the confined compartment at a certain rate but are not all instantaneously moved to this compartment. We show that this model admits an analytical treatment in terms of an effective SIR-like dynamics, yielding implicit transcendental equations for the final epidemic size. However, when confinement is coupled to disease prevalence and the return rate to the susceptible state is sufficiently low, the system departs from this relatively simple behaviour and a rebound flow of confined individuals back to the susceptible compartment can trigger secondary outbreaks. This produces damped oscillations in the final epidemic size as a function of the confinement strength that are absent both in the classical SIR model and in the constant-rate confinement case.  Although the NPIs modelled here are less costly than hard lockdowns, they still entail significant economic and social costs (e.g. mass-media campaigns, work-from-home incentives, financial relief) and are therefore expected to be sustained only for finite periods. This raises the question of  when the campaign should be launched in order to minimise the final epidemic size. We investigate the optimal timing of a finite-duration confinement campaign within this framework, and show that while a similar optimal start time exists in both confinement regimes, the confinement mechanism itself (spontaneous versus prevalence-driven) shapes the nature of suboptimal outcomes in qualitatively different ways.

\section{The SIRC model}
\label{sec:model}

\begin{figure}[!t]
    \centering
    \includegraphics[width=0.42\textwidth]{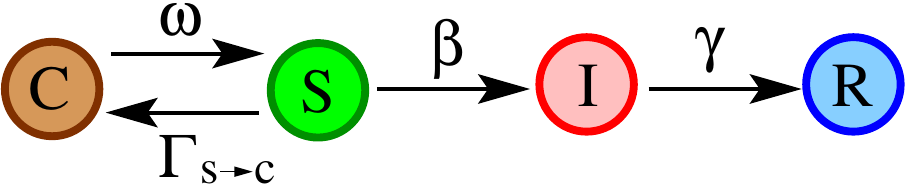}
    \caption{Schematic illustration of the SIRC compartment model. A susceptible ($S$) agent can either enter confinement ($C$) at rate $\Gamma_{s\to c}$ or become infected at rate $\beta$ upon contact with infected ($I$) agents. Confined agents leave isolation at rate $\omega$, while infected agents recover ($R$) at rate $\gamma$.}
    \label{fig:compartments}
\end{figure}

We consider probably the simplest extension of the Susceptible-Infected-Recovered (SIR) model \cite{kermack_contribution_1927, kermack_contributions_1932,hethcote_mathematics_2000} that incorporates confinement, by adding a compartment for Confined (C) agents (see Fig.~\ref{fig:compartments}).  The model tries to capture the mechanism of individual social isolation by incorporating an extra compartment corresponding to a state where individuals are confined at home, reducing the risk of infection to a minimum, which, for the sake of simplicity, we consider to be zero. That is, we assume that susceptible agents may avoid contracting the disease by moving to the confined compartment. Thus, both susceptible and confined agents represent "healthy" individuals, i.e., those who have not been infected. We consider confinement as an individual decision influenced by government policies aimed at mitigating the impact of an epidemic. For example, we could consider that these policies are disseminated through mass media channels encouraging individuals to remain at home.

Within a mean-field version of the model, susceptible agents can either become infected at a rate $\Gamma_{s \to i}=\beta \rho_i$, or be confined at a rate $\Gamma_{s \to c}$ (defined later) and return to the susceptible state at a constant rate $\Gamma_{c \to s}=\omega$, so that the mean confinement time is $1/\omega$. We use a constant rate for the transition away from the confined compartment in order to represent the phenomenon of confinement fatigue, where people stay confined for a certain amount of time. A constant rate implies exponentially distributed confinement times, which is a simplification, but one that keeps the model analytically tractable and captures the essential effect of fatigue. As in the SIR model, infected agents recover at a rate $\Gamma_{i \to r}=\gamma$ (see Fig.~\ref{fig:compartments}). 

We study the model considering two possible forms for the confinement rate $\Gamma_{s \to c}$. In the first and simplest analysed form, confinement rate is a constant $\Gamma_{s \to c} = \alpha$ representing a spontaneous, constant confinement pressure that does not depend on the state of the epidemic. In the second one, confinement rate is proportional to the fraction of infectious individuals $\Gamma_{s\to c}=\eta\,\rho_i$, so that the pressure to confine grows as the outbreak becomes larger. This is motivated by the fact that  the perceived risk tends to grow with the prevalence of the disease. We assume that individuals are aware of this increased risk either by mass media broadcasts or word of mouth, but in either case they get access to accurate information about $\rho_i$. For the sake of simplicity, we have chosen to model the confinement rate as a linear function of $\rho_i$, but it should be noted that this relationship could take different functional forms \cite{perra_towards_2011,mummert_get_2013, mahmud_adaptive_2025, cabrera_sir-type_2021}. 

\section{Results}
\subsection{Spontaneous confinement}
\label{sec:confinement constant}

\begin{figure}[!t]
    \centering
    \includegraphics[width=\textwidth]{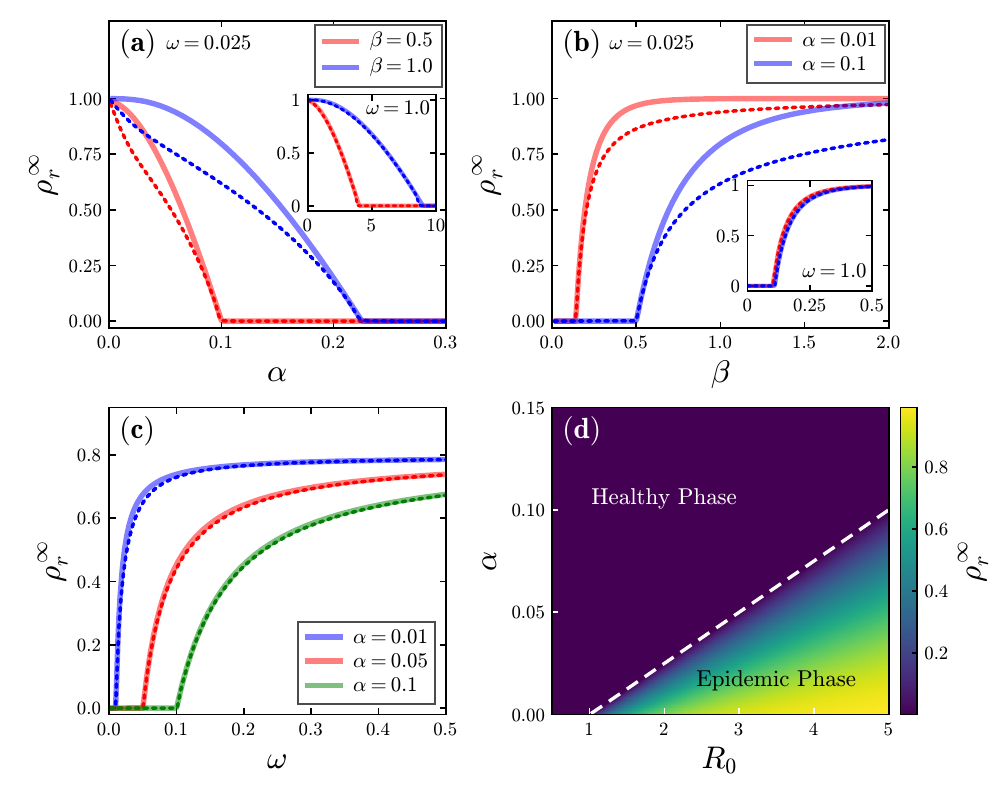}

    \caption{(a) Fraction of ever-infected agents $\rho_r^{\infty}$ vs confinement rate $\Gamma_{s \to c}=\alpha$ for $\gamma=0.1$ and $\omega=0.025$. (b) $\rho_r^{\infty}$ vs $\beta$ for $\gamma=0.1$ and $\omega=0.025$. (c) $\rho_r^{\infty}$ vs $\omega$ for $\gamma=0.1$ and $\beta=0.2$. Each curve in panels (a), (b) and (c) corresponds to the value of $\beta$, $\alpha$ indicated in the legend. In panels (a)--(c), dashed curves represent the stationary value of $\rho_r(t)$ obtained by numerical integration of Eqs.~\eqref{eq:d-rho-dt-1} up to time $t=2000$, $\rho_r^{stat}$, while solid curves represent the approximate analytical solution from the transcendental Eq.~\eqref{eq:rhor-infty-1}. (d) Heat map of $\rho_r^{\infty}$ in the $R_0$--$\alpha$ plane for $\gamma=0.1$ and $\omega=0.025$. The dashed line is the analytical approximation from Eq.~\eqref{eq:alpha_c}, which denotes the transition between the healthy and epidemic phases. The initial condition in all panels consisted of a very small fraction of infected agents $\rho_i^0=10^{-6}$ and the rest of the agents being susceptible, $\rho_s^0=1-10^{-6}$ ($\rho_c^0=\rho_r^0=0$).} 
    \label{fig:R-alpha-beta-omega}
\end{figure}

Here we analyse the simplest scenario, in which susceptible individuals enter the confined compartment at a constant rate $\Gamma_{s \to c}=\alpha$. This may represent an independent action of individuals who voluntarily adhere to the information campaign, as well as return to the free state again, without the need for any type of interaction. The dynamics of this model are described by the following system of coupled ODEs:   
\begin{subequations}
    \begin{align}
        \label{eq:d-rhoc-dt-1}
        \Dot{\rho_{c}}(t) &= \alpha \rho_{s}(t) - \omega \rho_{c}(t), \\
        \label{eq:d-rhos-dt-1}
        \Dot{\rho_{s}}(t) &= \omega \rho_{c}(t) - \alpha \rho_{s}(t) - \beta \rho_{s}(t) \rho_i(t), \\
        \label{eq:d-rhoi-dt-1}
        \Dot{\rho_i}(t) &= \beta \rho_{s}(t) \rho_i(t) - \gamma \rho_i(t), \\
        \label{eq:d-rhor-dt-1}
        \Dot{\rho_r}(t) &= \gamma \rho_i(t),
    \end{align}
    \label{eq:d-rho-dt-1}
\end{subequations}
where $\rho_c(t)$, $\rho_s(t)$, $\rho_i(t)$ and $\rho_r(t)$ are the respective fractions of confined, susceptible, infected, and recovered agents at time $t$, with $\rho_c(t)+\rho_s(t)+\rho_i(t)+\rho_r(t)=1$ for all time $t \ge 0$. Adding Eqs.~\eqref{eq:d-rhoc-dt-1} and \eqref{eq:d-rhos-dt-1} we obtain the reduced system
\begin{subequations}
    \begin{align}
        \label{eq:d-rhoh-dt-2}
        \Dot{\rho_{h}}(t) &= - \beta \rho_{s}(t) \rho_i(t), \\
        \label{eq:d-rhoi-dt-2}
        \Dot{\rho_i}(t) &= \beta \rho_{s}(t) \rho_i(t) - \gamma \rho_i(t), \\
        \label{eq:d-rhor-dt-2}
        \Dot{\rho_r}(t) &= \gamma \rho_i(t),
    \end{align}
    \label{eq:d-rho-dt-2}
\end{subequations}
where $\rho_h(t)=\rho_c(t)+\rho_s(t)$ is the fraction of healthy agents [$\rho_h(t)+\rho_i(t)+\rho_r(t)=1$ for $t\ge 0$]. Equations~\eqref{eq:d-rho-dt-2} look very similar to those of the SIR model but with an infection rate proportional to $\rho_{s}$ instead of $\rho_h$, given that only $S$-agents can become infected. However, within a \textit{quasi-steady approximation} we can express $\rho_s$ as a function of $\rho_h$ by assuming that $\rho_c$ behaves as a fast variable in the $\alpha, \omega \gg \beta, \gamma$ limit, that is, the steady state proportion of $\rho_c$ and $\rho_s$ is reached much faster than the steady state of the epidemiological process. This requires the third term in Eq.~\eqref{eq:d-rhos-dt-1} to be much smaller than the other two terms. Thus, we can consider the quasi-stationary state of Eq.~\eqref{eq:d-rhoc-dt-1} and find the approximate relation $\rho_{c}(t) \simeq \frac{\alpha}{\omega}\rho_{s}(t)$ between $\rho_{c}$ and $\rho_{s}$. Then, 
\begin{equation}
    \rho_s(t) \simeq\frac{\rho_h(t)}{1+\alpha/\omega},
\end{equation}
and thus the system of Eqs.~\eqref{eq:d-rho-dt-2} can be approximated as
\begin{subequations}
    \begin{align}
        \label{eq:d-rhoh-dt-3}
        \Dot{\rho_{h}}(t) &\simeq - \Tilde{\beta} \rho_{h}(t) \rho_i(t), \\
        \label{eq:d-rhoi-dt-3}
        \Dot{\rho_i}(t) &\simeq \Tilde{\beta} \rho_{h}(t) \rho_i(t) - \gamma \rho_i(t), \\
        \label{eq:d-rhor-dt-3}
        \Dot{\rho_r}(t) &\simeq \gamma \rho_i(t),
    \end{align}
    \label{eq:d-rho-dt-3}
\end{subequations}
which describes the dynamics of a classical SIR model with a reduced effective infection rate
\begin{equation}
    \Tilde{\beta} \equiv \frac{\beta}{1+\frac{\alpha}{\omega}} \le \beta,
    \label{eq:effective-rate}
\end{equation}
where healthy (confined and susceptible) agents play the role of susceptible agents. The advantage of mapping the SIRC dynamics [Eqs.~\eqref{eq:d-rho-dt-1}] into an equivalent HIR dynamics [Eqs.~\eqref{eq:d-rho-dt-3}] is that we can obtain an analytical solution for the fraction of ever-infected agents $\rho_r^{\infty} \equiv \lim_{t\to\infty}\rho_r(t)$ (total recovered) in the form of a transcendental equation. Indeed, dividing Eq.~\eqref{eq:d-rhoh-dt-3} by Eq.~\eqref{eq:d-rhor-dt-3} we obtain the ODE $d\rho_h/d\rho_r=-\Tilde{\beta} \rho_h/\gamma$, whose solution 
\begin{equation}
    \rho_h(t) = \rho_h^{0} \exp\left[-\frac{\Tilde{\beta}}{\gamma}\left(\rho_r(t)-\rho_r^{0}\right) \right]
    \label{eq:rhoh-t}
\end{equation}
relates $\rho_h$ and $\rho_r$ at all times. Here $\rho_h^{0}$ and $\rho_r^{0}$ are the initial fractions of healthy and recovered agents, respectively. In the $t\to\infty$ limit, we have that $\rho_h^{\infty}+\rho_r^{\infty}=1$ ($\rho_i^{\infty}=0$), and thus we obtain the following closed equation for $\rho_r^{\infty}$:
\begin{equation}
    \rho_r^{\infty} = 1-\rho_h^{0} \, \exp\left[-\frac{\Tilde{\beta}}{\gamma}\left(\rho_r^{\infty}-\rho_r^{0}\right)\right],
    \label{eq:rhor-infty-1}
\end{equation}
which relates $\rho_r^{\infty}$ to the \textit{effective basic reproduction number} $\Tilde{\beta}/\gamma$ and the initial condition given by $\rho_h^0$ and $\rho_r^0$. If, initially, the fraction of infected agents is very small ($\rho_i^0 \ll 1$, $\rho_h^0+\rho_r^0 \simeq 1$), Eq.~\eqref{eq:rhor-infty-1} has two solutions: $\rho_r^{\infty}>\rho_r^0$ corresponding to the epidemic phase where the disease spreads over a finite fraction of the population, and $\rho_r^{\infty}=\rho_r^0$ corresponding to the healthy phase where the disease vanishes quickly. The transition threshold between the two phases is obtained by considering the limit $\rho_r^{\infty} \to \rho_r^0$ in Eq.~\eqref{eq:rhor-infty-1}, leading to the equation $(\rho_r^{\infty}-\rho_r^0)\left[1-\frac{\Tilde{\beta}}{\gamma}(1-\rho_r^0) \right]=0$, from which we obtain the relation
\begin{equation}
    \frac{\beta(1-\rho_r^0)}{\gamma \left(1+\frac{\alpha}{\omega} \right)} = 1
    \label{eq:transition}
\end{equation}
at the transition point. Then, the "critical strength" of the information campaign for a given basic reproduction number $R_0 \equiv \beta/\gamma$ is
\begin{eqnarray}
    \alpha_c =  
\begin{cases}
    \left[ R_0 (1-\rho_r^0) -1 \right] \omega & \mbox{for $R_0 \ge \frac{1}{(1-\rho_r^0)}$}, \\
    0 & \mbox{for $R_0 < \frac{1}{(1-\rho_r^0)}$}.
\end{cases}
\label{eq:alpha_c}
\end{eqnarray}
To test these results we integrated numerically the system of Eqs.~\eqref{eq:d-rho-dt-1} with an initial condition that corresponds to infecting a very small fraction of agents in a fully susceptible population, i.e., $\rho_i^0=10^{-6}$, $\rho_s^0=1-10^{-6}$, and $\rho_c^0=\rho_r^0=0$. In Fig.~\ref{fig:R-alpha-beta-omega} we plot $\rho_r^{\infty}$ as a function of $\alpha$ [panel (a)], $\beta$ [panel (b)] and $\omega$ [panel (c)], corresponding to the stationary value of $\rho_r(t)$, $\rho_r^{stat}$ (dashed), from the numerical integration of Eqs.~\eqref{eq:d-rho-dt-1}. We also plot for comparison the analytical approximation given by Eq.~\eqref{eq:rhor-infty-1} (solid lines).  In the insets of Figs.~\ref{fig:R-alpha-beta-omega}(a) and (b) we observe that the agreement between the curves improves as $\omega$ is increased to the value $\omega=1.0$, as compared to the case $\omega=0.025$ of the main panels, where the steady-state condition $\omega \gg \beta, \gamma$ is clearly not fulfilled.  However, we see that for all parameter values the approximation Eq.~\eqref{eq:rhor-infty-1} captures very well the behaviour of $\rho_r^{stat}$ as the system approaches the transition point [Figs.~\ref{fig:R-alpha-beta-omega}(a)-(c)]. This happens because in that region of parameters the spread of the disease is small [$\rho_i(t) \ll 1$ for $t\ge 0$] and thus the condition for the third term in Eq.~\eqref{eq:d-rhos-dt-1} to be smaller than the first and second terms is satisfied for all times. Figure~\ref{fig:R-alpha-beta-omega}(d) shows the heat map that reveals the phase diagram in the $R_0$--$\alpha$ space, where the transition (dashed) line that separates the healthy and epidemic phases corresponds to Eq.~\eqref{eq:alpha_c} with initial condition $\rho_r^0=0$, i.e., no recovered individuals at the beginning ($t=0$).

\subsection{Confinement induced by disease prevalence}
\label{sec:confinement prevalence}

\begin{figure}[!t]
    \centering
    \includegraphics[width=\textwidth]{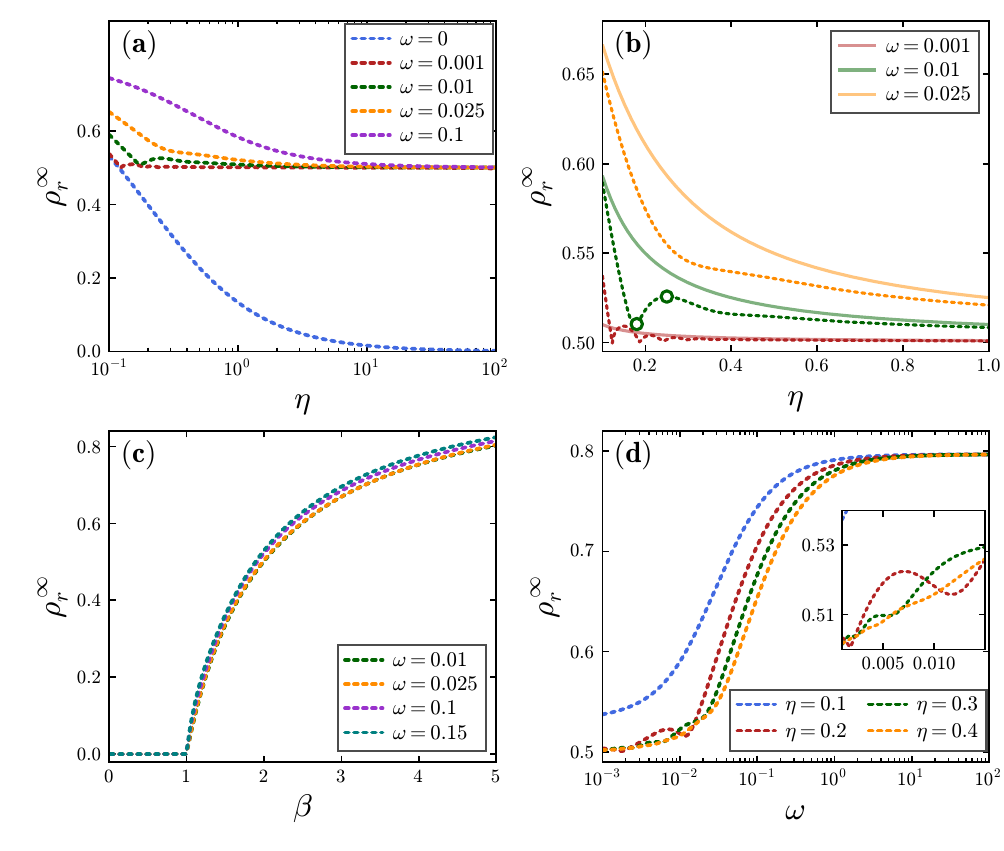}
    \caption{(a) Fraction of ever-infected agents $\rho_r^{\infty}$ vs amplitude of confinement rate $\eta$ ($\Gamma_{s \to c}=\eta \rho_i$) in a log-linear scale, for $\beta=0.2$ and $\gamma=0.1$, estimated as the stationary value $\rho_r^{stat}$ from Eqs.~\eqref{eq:d-rho-dt-4}. Each dashed curve corresponds to the value of $\omega$ indicated in the legend. (b) Same as panel (a) in linear scale for three values of $\omega$, showing the comparison with the approximate analytical solution given by the transcendental Eq.~\eqref{eq:rhor-infty-3} (solid curves). The quasi-steady approximation fails to capture the oscillations that appear in the intermediate range of $\eta$, and improves as $\eta$ becomes larger. The two highlighted empty circles on the curve for $\omega=0.01$, at $\eta=0.18$ and $\eta=0.25$, are the cases whose time evolution is analysed in Supplementary Fig. S2. (c) $\rho_r^{\infty}$ vs $\beta$ for $\gamma= 1.0$, $\eta=3.0$ and the values of $\omega$ indicated in the legend. (d) $\rho_r^{\infty}$ vs $\omega$ for $\beta = 0.2$, $\gamma=0.1$ and the values of $\eta$ indicated in the legend. Oscillations happen at intermediate values of $\eta$, as better shown in the inset. }
    \label{fig:R-eta-beta-omega}
\end{figure}

We now consider a more complex scenario where information regarding the population's disease prevalence affects the confinement behaviour of agents. We assume that individuals are more likely to become confined when there are more cases of infections. We model this behaviour in a simple way, by assuming that the confinement rate is proportional to the disease prevalence, i.e., $\Gamma_{s \to c}=\eta \rho_i(t)$. Then, the ODEs for the dynamics of this system are 
\begin{subequations}
    \begin{align}
        \label{eq:d-rhoc-dt-4}
        \Dot{\rho_{c}}(t) &= \eta \rho_{s}(t) \rho_{i}(t) - \omega \rho_{c}(t), \\
        \label{eq:d-rhos-dt-4}
        \Dot{\rho_{s}}(t) &= \omega \rho_{c}(t) - (\eta+\beta) \rho_{s}(t) \rho_i(t), \\
        \label{eq:d-rhoi-dt-4}
        \Dot{\rho_i}(t) &= \beta \rho_{s}(t) \rho_i(t) - \gamma \rho_i(t), \\
        \label{eq:d-rhor-dt-4}
        \Dot{\rho_r}(t) &= \gamma \rho_i(t).
    \end{align}
    \label{eq:d-rho-dt-4}
\end{subequations}
As in the previous section, we integrated these equations numerically and investigated the behaviour of $\rho_r^{\infty}$ with $\eta$, $\beta$ and $\omega$. Results are shown in Fig.~\ref{fig:R-eta-beta-omega}. In Fig.~\ref{fig:R-eta-beta-omega}(a) we observe that the curve $\rho_r^{\infty}(\eta)$ exhibits damped oscillations when $\omega$ is low enough ($\omega < 0.02$) for an intermediate range of $\eta$ (see inset), unlike in the previous case of constant confinement rate $\Gamma_{s \to c}=\alpha$, where $\rho_r^{\infty}$ decays monotonically with $\alpha$ [see Fig.~\ref{fig:R-alpha-beta-omega}(a)]. Therefore, we see that the addition of a confinement rate proportional to the disease prevalence $\rho_i$ gives rise to oscillations in $\rho_r^{\infty}(\eta)$ that vanish as $\eta$ increases, and that $\rho_r^{\infty}$ decays to a finite value for $\eta \gg 1$.   Oscillations are also exhibited in the curve $\rho_r^{\infty}(\omega)$ for certain values of $\eta$ [see Fig.~\ref{fig:R-eta-beta-omega}(d)], particularly when $\omega \ll \beta, \eta, \gamma$. The  $\rho_r^{\infty}(\beta)$ curve exhibits a similar behaviour to that of the classical SIR model, with a critical transition at $\beta = \gamma$ [Fig.~\ref{fig:R-eta-beta-omega}(c)]. As expected, $\rho_r^{\infty}(\beta)$  increases with $\omega$. 

In order to understand the oscillatory behaviour with $\eta$, we analysed in detail the limiting cases of $\omega = 0$ and $\omega = 0.01$ (Supplementary Material, Secs. S1 and S2). In the case where confined individuals do not return to the susceptible compartment, the system of Eqs.~\eqref{eq:d-rho-dt-4} can be solved exactly in terms of a transcendental equation for the final epidemic size, showing no oscillations (Supplementary Fig. S1). This indicates that oscillations are a result of the combination of confinement and release. In the case of $\omega = 0.01$, the flow from the confined to the susceptible compartment pushes the $R_{\mbox{\tiny eff}}(t) = \rho_s \frac{\beta}{\gamma}$ above one, causing a resurgence of the infected compartment (see Supplementary Fig. S2). The sum of sizes of both outbreaks is non-monotonic and gives rise to a "bump" in $\rho_r^{\infty}(\eta)$ (for $\omega = 0.01$, a maximum at $\eta \simeq 0.25$, see Fig.~\ref{fig:R-eta-beta-omega}(b)).

As in the spontaneous confinement case, we can derive an analytic approximation for the prevalence-driven confinement case. Following the approach of Sec.~\ref{sec:confinement constant}, we consider $\eta, \omega \gg \beta, \gamma$, take the quasi-stationary state of Eq.~\eqref{eq:d-rhoc-dt-4}, and write $\rho_c(t) \simeq \frac{\eta}{\omega} \rho_i(t) \rho_s(t)$, from which $\rho_h(t) \simeq \left[1+ \frac{\eta}{\omega} \rho_i(t)  \right] \rho_s(t)$. Then, Eqs.~\eqref{eq:d-rho-dt-4} can be approximated as Eqs.~\eqref{eq:d-rho-dt-3} with a time-dependent effective infection rate
\begin{equation}
    \Tilde{\beta}(t) =\frac{\beta}{1+\frac{\eta}{\omega} \rho_i(t)} \le \beta.
    \label{eq:effective-rate-1}
\end{equation}
It turns out that it is possible to obtain an analytical solution of this particular SIR-like model with a prevalence-dependent infection rate in terms of a transcendental equation, as in Sec.~\ref{sec:confinement constant}. Starting from the system of Eqs.~\eqref{eq:d-rho-dt-3}, we divide Eq.~\eqref{eq:d-rhor-dt-3} by Eq.~\eqref{eq:d-rhoh-dt-3} and replace $\rho_i$ by $1-\rho_h-\rho_r$ to obtain the following linear ODE that relates $\rho_h$ and $\rho_r$:
\begin{eqnarray}
    \frac{d \rho_r}{d \rho_h} = a + \frac{b}{\rho_h} + \frac{a \rho_r}{\rho_h},
\end{eqnarray}
where we have defined $a \equiv \frac{\eta \gamma}{\beta \omega}$ and $b \equiv - \frac{\gamma(1+\eta/\omega)}{\beta}$. The solution of this ODE is
\begin{eqnarray}
    \rho_r = - \frac{b}{a} + \frac{a \rho_h}{(1-a)} + \mathcal{C} \rho_h^a,
\end{eqnarray}
for $a \ne 0,1$, where $\mathcal{C}=\left[\rho_r^0+b/a-a \rho_h^0/(1-a) \right] (\rho_h^0)^{-a}$ is a constant determined by the initial condition given by $\rho_h^0$ and $\rho_r^0$.  Substituting this value of $\mathcal{C}$ we obtain the following expression that relates $\rho_r$ and $\rho_h$ for all times $t \ge 0$:
\begin{eqnarray}
    \rho_r(t) = \frac{-b}{a} + \frac{a \rho_h(t)}{1-a} + \left[\rho_r^0 + \frac{b}{a} -\frac{a \rho_h^0}{1-a} \right] (\rho_h^0)^{-a} [\rho_h(t)]^a.
    \label{eq:rr-rs}
\end{eqnarray}
The solution in the long time limit $t \to \infty$ requires the absence of infected agents ($\rho_i^{\infty}=0$), i.e. $\rho_h^{\infty}+\rho_r^{\infty}=1$, and thus we obtain from Eq.~\eqref{eq:rr-rs} the following transcendental equation for the fraction of recovered agents at the end of the epidemic:   
\begin{eqnarray}
    \rho_r^{\infty} = a - \frac{b(1-a)}{a} + \left[\left( \rho_r^0 + \frac{b}{a} \right)(1-a) - a \rho_h^0 \right] (\rho_h^0)^{-a} \left( 1-\rho_r^{\infty} \right)^a.
    \label{eq:rr-rs-1}
\end{eqnarray}
Finally, for an initial condition where only a few agents are infected while the rest are susceptible ($\rho_h^0 \simeq 1$, $\rho_r^0=0$) we obtain, after replacing the values of the constants $a$ and $b$,
\begin{eqnarray}
    \rho_r^{\infty} = \left(1+\frac{\omega}{\eta}-\frac{\gamma}{\beta} \right) \left[1 - (1-\rho_r^{\infty})^{\frac{\eta \gamma}{\beta \omega}} \right].
    \label{eq:rhor-infty-3}
\end{eqnarray}
The solution $\rho_r^{\infty}$ vs $\eta$ from Eq.~\eqref{eq:rhor-infty-3} is plotted in Fig.~\ref{fig:R-eta-beta-omega}(b) (solid curves) and compared with the numerical integration of Eqs.~\eqref{eq:d-rho-dt-4} (dashed curves). We observe large discrepancies at low values of $\eta$, where the condition $\eta \gg \beta$, $\gamma$ of the quasi-steady approximation is not fulfilled; however, the agreement improves as $\eta$ becomes larger. Unfortunately, the behaviour in the range of $\eta$ where oscillations emerge is not properly captured by the approximation, which only displays monotonic decays. Nevertheless, Eq.~\eqref{eq:rhor-infty-3} predicts that $\rho_r^{\infty} \to 1-\gamma/\beta=1/2$ as $\eta \to \infty$, in agreement with the numerical integration. This result reveals that, when confinement is proportional to the disease prevalence, it is not possible to take the system to the healthy phase (avoid disease propagation) by increasing the strength of the confinement rate $\eta$, which converges to an asymptotic value that is independent of the returning rate $\omega$.

\section{Optimal moment for launching the information campaign}
\label{sec:optimal}

The SIRC model assumes that there is a permanent intervention, for example, one spread through mass media advising people to stay home to reduce contagions. However, sustaining a campaign of this nature over an extended period entails socioeconomic costs that policymakers must take into account. Therefore, it seems reasonable to think that an information campaign cannot last for long and, in practice, it can only be applied for a finite time period. Given a limited intervention budget in terms of the maximum duration of the campaign, a key question that arises is when to launch the campaign in order to obtain the largest impact on disease containment, that is, to minimise the total number of individuals ever infected (i.e., $\rho_r^{\infty}$). Taking this into account, we assume in the SIRC model that the campaign effects on confinement start at a given time $t_{\mbox{\tiny ini}}$ within a time window $[0,T]$ that defines the intervention phase, and can last for a maximum period $\tau$.

\subsection{Control on the spontaneous confinement model}

For the sake of simplicity, we consider that the spontaneous confinement is turned on ($\Gamma_{s \to c}=0 \to \alpha$) at a time $t_{\mbox{\tiny ini}}$ and turned off ($\Gamma_{s \to c}=\alpha \to 0$) after a time $\tau$, or when the intervention period finishes at time $T$ if the tentative ending time $t_{\mbox{\tiny ini}}+\tau$ exceeds $T$.  Here we are restricting our study to the case where the campaign efforts are deployed all at once, instead of splitting the allowed period $\tau$ into different time intervals, which would increase the complexity of the analysis. This leads to the following time-dependent spontaneous confinement rate:
\begin{equation}
    \Gamma_{s \to c}(t) =
    \begin{cases}
        \alpha & \text{for } t_{\mathrm{ini}} \le t \le \min(t_{\mathrm{ini}}+\tau, T), \\
        0      & \text{otherwise.}
    \end{cases}
    \label{eq:alpha-t}
\end{equation}

\begin{figure}[!t]
  \centering
    \includegraphics[width=\textwidth]{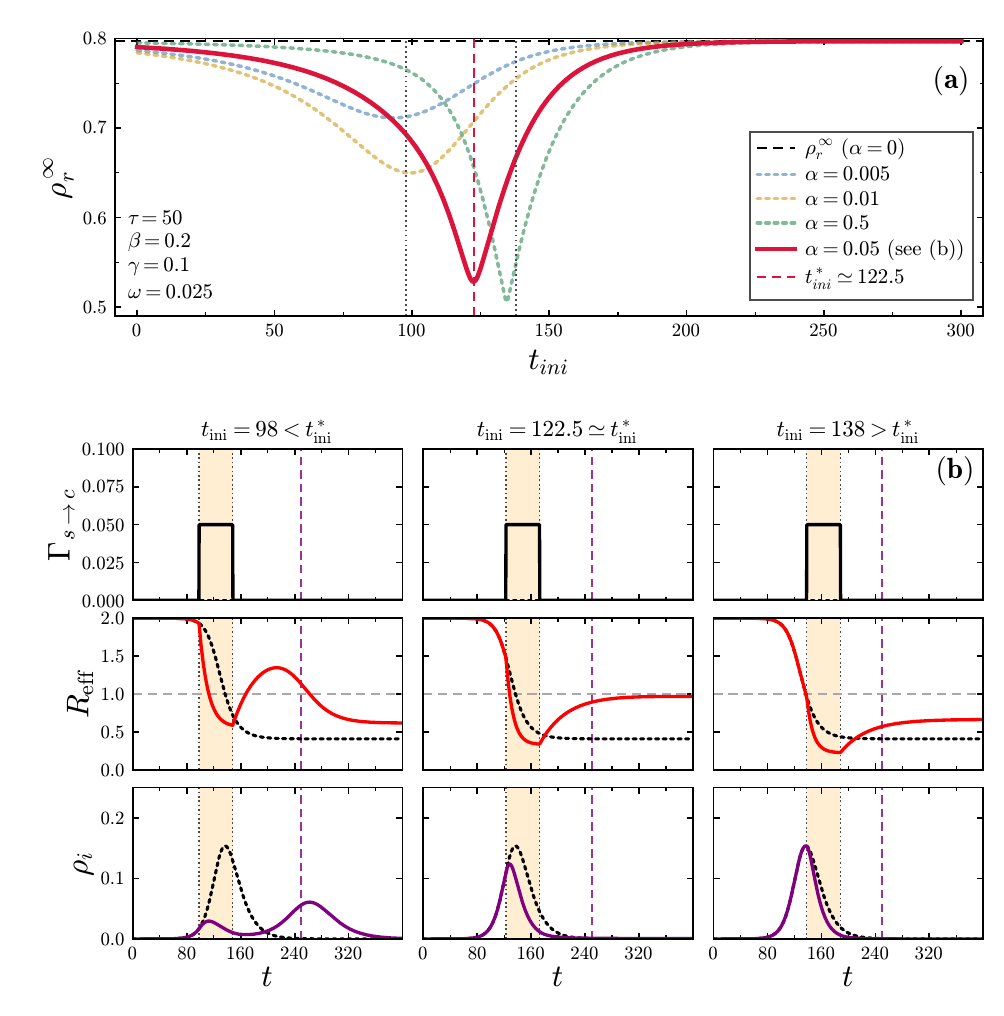}
  \caption{Results for the control model with spontaneous confinement. (a) Final fraction of recovered individuals $\rho_r^\infty$ as a function of the pulse start time $t_{\mathrm{ini}}$. Each dotted curve corresponds to a different value of $\alpha$, as indicated in the legend, while the solid thicker curve corresponds to the value $\alpha=0.05$ used in panel (b). This curve reaches its minimum at the optimal starting time $t_{\mathrm{ini}}^*\simeq 122.5$ (vertical red dashed line). The two black vertical dotted lines indicate the start times $t_{\mathrm{ini}}=98$ and $t_{\mathrm{ini}}=138$ studied in panel (b). (b) Temporal dynamics of the system variables for $t_{\mathrm{ini}}=98<t_{\mathrm{ini}}^*$, $t_{\mathrm{ini}}=122.5\simeq t_{\mathrm{ini}}^*$ and $t_{\mathrm{ini}}=138>t_{\mathrm{ini}}^*$. Black dotted lines show the baseline scenario without intervention ($\Gamma_{s \to c}=0$, SIR dynamics), while vertical violet dashed lines indicate the end of the control period at $t=T$.} \label{fig:alpha_model_completo}
\end{figure}

\begin{figure}[!t]
    \centering
    \includegraphics[width=\textwidth]{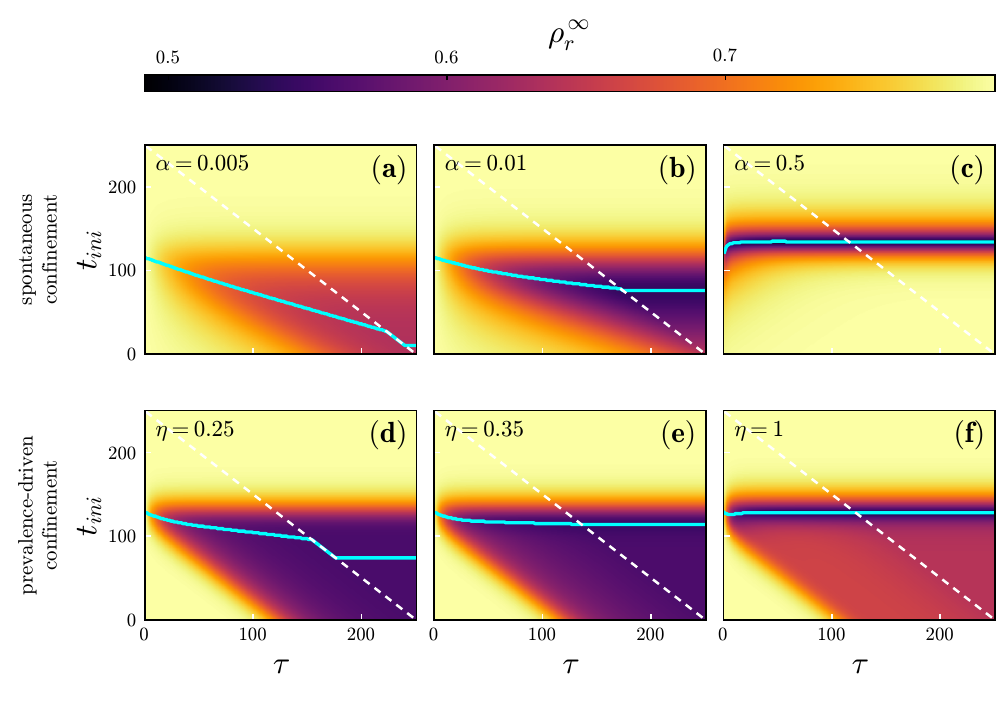}

    \caption{Heatmaps of the fraction of ever recovered individuals $\rho_r^\infty$ in the $\tau$--$t_{\mbox{\tiny ini}}$ space for the spontaneous confinement model (top row, $\alpha=0.005$, $0.01$ and $0.5$ in panels (a)--(c)) and the prevalence-driven confinement model (bottom row, $\eta=0.25$, $0.35$ and $1.0$ in panels (d)--(f)), for $\beta=0.2$, $\gamma=0.1$, $\omega=0.025$ and $T=250$. The cyan solid line denotes the optimal beginning time $t_{\mbox{\tiny ini}}^*$, and the dashed line the value $t_{\mbox{\tiny ini}}=T-\tau$.}
    \label{fig:heatmap-tini-tau-alpha}
\end{figure}

In Fig.~\ref{fig:alpha_model_completo} we show the behaviour of the final fraction of recovered agents $\rho_r^{\infty}$ as a function of the beginning time of confinement measures $t_{\mbox{\tiny ini}}$ for various values of its strength $\alpha$ [panel (a)], for a given set of parameters. We observe that the intervention can significantly reduce the impact of the epidemic, from $\rho_r^{\infty} \simeq 0.8$ (no intervention) to $\rho_r^{\infty} \simeq 0.5$ (for $\alpha=0.5$), by tuning $t_{\mbox{\tiny ini}}$. We also see that $\rho_r^{\infty}$ is non-monotonic with $t_{\mbox{\tiny ini}}$ and exhibits a minimum at an optimal time $t^*_{\mbox{\tiny ini}}$ that depends on $\tau$  and particularly on $\alpha$ (see top panels of Fig.~\ref{fig:heatmap-tini-tau-alpha}). Besides, $t^*_{\mbox{\tiny ini}}$ increases with  $\alpha$ and slowly decreases with $\tau$, and seems to approach a fixed value.

In order to better grasp what led to the presence of an optimal time to start the intervention  $t^*_{\mbox{\tiny ini}}$, we studied the time evolution of the infectious compartment $\rho_i(t)$ and the effective reproductive number $R_{\mbox{\tiny eff}}(t)$ for $t_{\mbox{\tiny ini}}$ values both below and above $t^*_{\mbox{\tiny ini}}$, and at $t_{\mbox{\tiny ini}} \simeq t^*_{\mbox{\tiny ini}}$. Results are shown in Fig \ref{fig:alpha_model_completo}(b). We can see that launching the control measure at $t_{\mbox{\tiny ini}}=98$ (before $t^*_{\mbox{\tiny ini}}$) leads to the surge of a second wave of infections (left column). This happens because right after the measure starts, the susceptible fraction $\rho_s(t)$ decreases due to the flow of agents towards the confinement compartment, reducing $R_{\mbox{\tiny eff}}$ below the threshold value $1.0$ and thus leading to a decrease of $\rho_i$. However, when the measure is over after a time $\tau$, $R_{\mbox{\tiny eff}}$ starts to increase and eventually exceeds $1.0$, generating a new increase in $\rho_i$. Starting the intervention at the optimal time $t^*_{\mbox{\tiny ini}}$ avoids the surge of a second wave, as $R_{\mbox{\tiny eff}}$ still increases after the measures are lifted but never exceeds the value $1.0$ (centre column). The optimal intervention time, $t^*_{\mbox{\tiny ini}}$, occurs shortly before,but not exactly at, the infection peak, when $R_{\mbox{\tiny eff}}$ falls below $1.0$. Conceptually, this is in concordance with results previously reported for abrupt temporary reductions of the infection rate \cite{atias_optimal_2025}. Finally, delaying the intervention further ($t_{\mbox{\tiny ini}}=138>t^*_{\mbox{\tiny ini}}$) does not trigger a second wave (right column), but results in more infections during the first wave than when the intervention is launched at $t^*_{\mbox{\tiny ini}}$. This is because the intervention begins after the infection peak, when $R_{\mbox{\tiny eff}}$ has already fallen below $1.0$. A stronger campaign, $\alpha=0.5$, shows the same qualitative behaviour, with a later optimal start time, $t^*_{\mbox{\tiny ini}}\simeq134.5$ (see Supplementary Fig. S3).

To perform a systematic study of the behaviour of the optimal time $t^*_{\mbox{\tiny ini}}$ we show in Figs.~\ref{fig:heatmap-tini-tau-alpha}(a)-(c) a heatmap for $\rho_r^{\infty}$ in the $\tau$--$t_{\mbox{\tiny ini}}$ space for three $\alpha$ values, for an intervention period $T=250$. The solid cyan line denotes $t^*_{\mbox{\tiny ini}}$ in the corresponding $2d$ parameter space.  We observe that, as $\tau$ increases, $t^*_{\mbox{\tiny ini}}$ decreases in panels (a) and (b), where $\alpha$ is low relative to the time scale of the disease $\gamma=0.1$, while it slightly increases for high $\alpha$ [panel (c)]. Depending on the $\alpha$ value, we observe up to three regimes in the behaviour of $t^*_{\mbox{\tiny ini}}$ with $\tau$. For low $\alpha$ [panels (a) and (b)], $t^*_{\mbox{\tiny ini}}$ decreases with $\tau$ until it reaches $T-\tau$, which defines a first regime. As we keep increasing $\tau$, in a second regime $t^*_{\mbox{\tiny ini}}$ takes the value $T-\tau$. A third regime appears when $t_{\mbox{\tiny ini}} + \tau > T$, where $t^*_{\mbox{\tiny ini}}$ takes a constant value. As $\alpha$ increases, the decay of $t^*_{\mbox{\tiny ini}}$ with $\tau$ in the first regime becomes slower, and eventually reverses its direction leading to an increase in $t^*_{\mbox{\tiny ini}}$ with $\tau$ for high $\alpha$ values [panel (c)]. Moreover, the $\tau$ range of the second regime becomes smaller as $\alpha$ increases, eventually vanishing [panel (c)], while the constant $t^*_{\mbox{\tiny ini}}$ value for the third regime becomes higher as $\alpha$ increases.  In addition to the dependence of $t^*_{\mbox{\tiny ini}}$ on the model parameters, we observe that increasing $\alpha$ narrows the range of $t_{\mbox{\tiny ini}}$ values for which the final epidemic size $\rho_r^{\infty}$ is reduced, concentrating this effect around $t^*_{\mbox{\tiny ini}}$ [see, for example, the differences between panels (a) and (c) of Fig. \ref{fig:heatmap-tini-tau-alpha}].

\subsection{Control on the prevalence-induced confinement model}

\begin{figure}[!t]
  \centering
    \includegraphics[width=\textwidth]{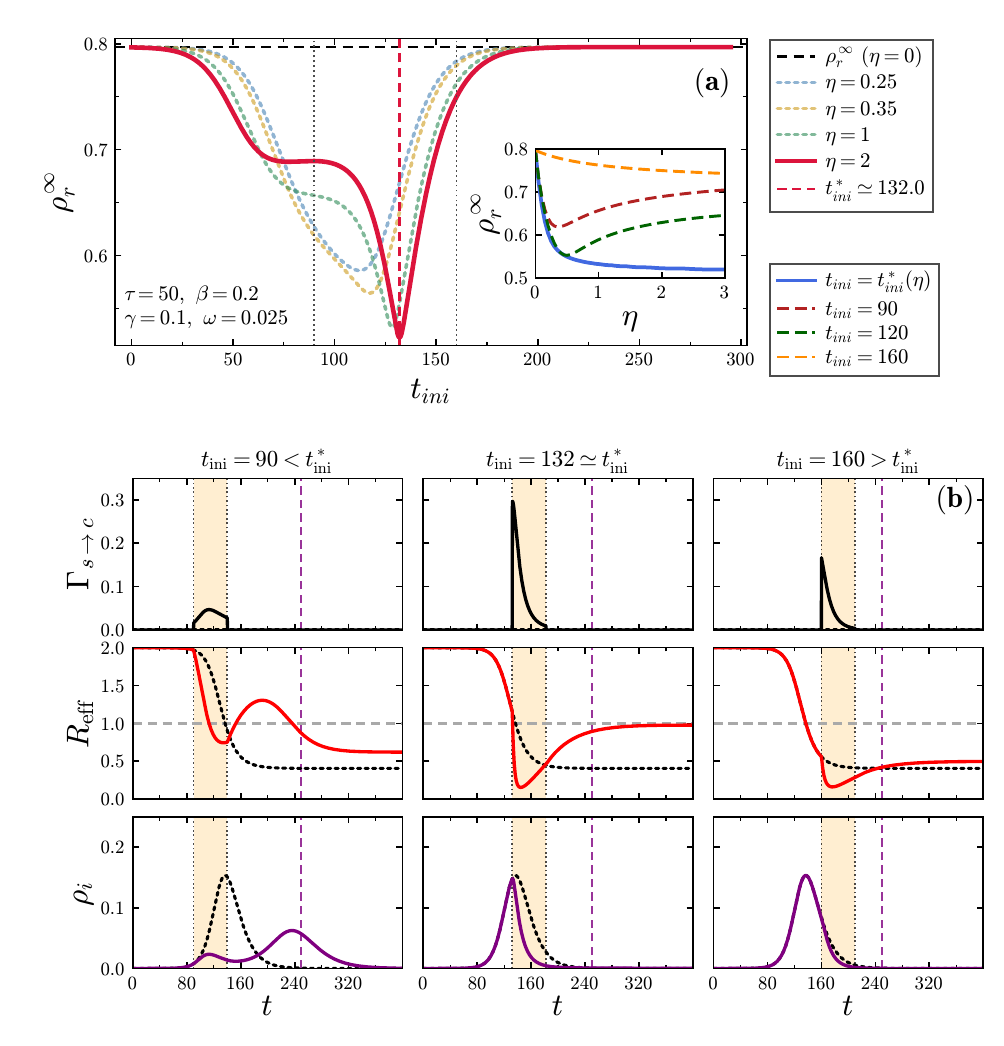}
  \caption{Results for the control model with prevalence-driven confinement. (a) Final fraction of recovered individuals $\rho_r^\infty$ as a function of the pulse start time $t_{\mathrm{ini}}$. Each dotted curve corresponds to the $\eta$ value indicated in the legend, whereas the solid curve corresponds to the value $\eta=2.0$ used in panel (b). The optimal choice $t_{\mbox{\tiny ini}}^*\simeq 132$ minimises $\rho_r^\infty$ (vertical red dashed line). The two vertical black dotted lines indicate the other studied values of $t_{\mbox{\tiny ini}}$ in (b), namely $90$ and $160$. Inset: $\rho_r^{\infty}$ vs $\eta$ for different beginning intervention times $t_{\mbox{\tiny ini}}$, for $\gamma=0.1$, $\beta=0.2$, $\omega=0.025$ and $T=250$. Dashed curves correspond to the value of $\rho^\infty_r$ vs $\eta$ for different suboptimal values $t_{\mbox{\tiny ini}}= 90, 120$ and $160$, while the solid line corresponds to the minimum $\rho_r^\infty[t^*_{\mbox{\tiny ini}}(\eta)]$ of the curve $\rho_r^\infty(t_{\mbox{\tiny ini}})$ for the corresponding $\eta$. 
  (b) Temporal dynamics of relevant system variables for $t_{\mbox{\tiny ini}}=90<t_{\mbox{\tiny ini}}^*$, $t_{\mbox{\tiny ini}}=132\simeq t_{\mbox{\tiny ini}}^*$ and $t_{\mbox{\tiny ini}}=160>t_{\mbox{\tiny ini}}^*$, for $\eta=2.0$. Black dotted lines show the temporal dynamics for the baseline scenario without intervention ($\Gamma_{s \to c}=0$, SIR dynamics), whereas vertical violet dashed lines indicate the end of the control period at $t=T$.}
  
  \label{fig:mi_figura_completa}
\end{figure}

Likewise, we can implement an analogous control strategy on the model where the confinement rate depends on disease prevalence:
\begin{equation}
    \Gamma_{s \to c}(t) =  
    \begin{cases}
        \eta  \rho_{i}(t) & \text{for } t_{\mathrm{ini}} \le t \le \min(t_{\mathrm{ini}}+\tau, T), \\
        0                  & \text{otherwise.}
    \end{cases}
    \label{eq:eta-t}
\end{equation}
In Fig.~\ref{fig:mi_figura_completa} we show the behaviour of the final fraction of recovered agents $\rho_r^{\infty}$ as a function of  $t_{\mbox{\tiny ini}}$  for various values of its strength $\eta$ [panel (a)]. As in the spontaneous confinement case, we observe that the intervention can significantly reduce the impact of the epidemic, from $\rho_r^{\infty} \simeq 0.8$ (no intervention) to $\rho_r^{\infty} \simeq 0.52$, by tuning $t_{\mbox{\tiny ini}}$. We also see that $\rho_r^{\infty}$ is non-monotonic with $t_{\mbox{\tiny ini}}$ and exhibits a minimum at an optimal time $t^*_{\mbox{\tiny ini}}$ that depends on $\tau$ and $\eta$ [Figs.~\ref{fig:heatmap-tini-tau-alpha}(d)-(f)]. Besides, $t^*_{\mbox{\tiny ini}}$ increases as $\eta$ increases, and seems to approach a constant value independent of $\tau$ [panel (f)]. Unlike the spontaneous confinement case, this model exhibits a transient plateau in the $\rho_r^{\infty}(t_{\mbox{\tiny ini}})$ curve before the optimal intervention time $t_{\mbox{\tiny ini}}^*$, where the final epidemic size remains nearly constant or decreases only slowly as $t_{\mbox{\tiny ini}}$ increases. This behaviour occurs for sufficiently large values of $\eta$, as illustrated by the curve for $\eta=2.0$ in Fig.~\ref{fig:mi_figura_completa}(a). The epidemic size associated with this plateau increases with the strength of the intervention $\eta$. Thus, although stronger interventions yield smaller epidemics when initiated at the optimal time $t_{\mbox{\tiny ini}}$, they can result in larger epidemics than weaker interventions when initiated earlier ($t_{\mbox{\tiny ini}}<t_{\mbox{\tiny ini}}^*$), as shown in Fig.~\ref{fig:mi_figura_completa}(a).  

As we did with the spontaneous confinement case, we studied the temporal dynamics of $\rho_i(t)$, $R_{\mbox{\tiny eff}}(t)$, and the flow of confinement $\eta\rho_i(t)$ for $\eta=2.0$ and three different values of $t_{\mbox{\tiny ini}}$ [see Fig.~\ref{fig:mi_figura_completa}(b)]: at $t_{\mbox{\tiny ini}}=90$ within the plateau of $\rho^{\infty}_r$, at the optimal time $t^*_{\mbox{\tiny ini}} \simeq 132$, and at $t_{\mbox{\tiny ini}}=160$ after the optimum. Starting the intervention at $t_{\mbox{\tiny ini}}=90$ leads to the surge of a second wave for high $\eta$ values, but it could also lead to a unique wave with a long tail for lower $\eta$ values [see Supplementary Fig.S4 for the lower-$\eta$ case, $\eta=0.5$]. As in the spontaneous confinement case, the optimal intervention time $t_{\mbox{\tiny ini}}^*$ occurs shortly before the infection peak, triggering a substantial flow of susceptible individuals into the confined compartment. This leads to a sharp decline in $R_{\mbox{\tiny eff}}$, which rises again after the intervention ends but remains below the threshold of $1.0$, thereby preventing a second wave. Finally, starting the intervention too late ($t_{\mbox{\tiny ini}}=160$) results in a single infection peak and a final recovered fraction that is higher than in the optimal case.

In Fig.~\ref{fig:heatmap-tini-tau-alpha} we observe the existence of three different regimes in the behaviour of $t^*_{\mbox{\tiny ini}}(\tau)$ for low values of $\eta$ [panels (d) and (e)], as in the spontaneous confinement case $\Gamma_{s \to c}=\alpha$, whereas $t^*_{\mbox{\tiny ini}}$ takes a rather constant value for large $\eta$ [panel (f)]. Unlike the $\Gamma_{s \to c}=\alpha$ case, if confinement is induced by prevalence the $t_{\mbox{\tiny ini}}$ range that leads to a reduction in epidemic size is not reduced with increasing strength $\eta$, and remains fairly stable in the studied parameter space. 

\section{Discussion and Conclusions}
\label{sec:conclusions}

In this paper we analyse the SIRC model, a minimal four-compartment extension of the classical SIR framework in which susceptible individuals adopt confinement measures at a finite rate, entering an explicit confined compartment where the risk of infection is zero. This formulation captures softly enforced or voluntary NPIs (e.g., mass-media awareness campaigns, work-from-home incentives, loosely enforced distancing recommendations) in which compliance at the population level builds up gradually rather than instantaneously, in contrast with the hard lockdowns typically assumed in the optimal-control literature, where the reproduction number is reduced discontinuously to a prescribed value in the optimal case  \cite{morris_optimal_2021, kruse_optimal_2020, balderrama_optimal_2022, ketcheson_optimal_2021}. We analysed the model under two confinement regimes: a spontaneous, constant rate $\alpha$, and a prevalence-driven rate $\eta\rho_i$ motivated by the dependence of individual behaviour on disease prevalence. In both cases, a quasi-steady approximation maps the SIRC dynamics onto an effective SIR model with a reduced transmission rate $\tilde{\beta}$, yielding implicit transcendental equations for the final epidemic size $\rho^\infty_r$. This approximation is accurate when the confinement and return rates $\alpha$ (or $\eta$) and $\omega$ are large compared with the epidemiological rates $\beta$ and $\gamma$; moreover, it captures the critical confinement strength $\alpha_c$ that separates the healthy and epidemic phases even when the condition on the confinement and return rates is not met. However, the approximation does not reproduce the oscillatory structure in $\rho^\infty_r(\eta)$ that emerges from the rebound flow $C \to S$ when $\omega$ is sufficiently low. These oscillations, absent in both the classical SIR model and the constant-rate confinement case, are a direct consequence of the interplay between prevalence-driven confinement and finite-duration isolation: confined susceptibles return to the susceptible pool and can push their fraction $\rho_s$ above the threshold $\gamma/\beta$, triggering secondary outbreaks whose amplitude depends non-monotonically on the confinement strength $\eta$.

Additionally, we studied the case where a control measure with the aforementioned characteristics (e.g., mass media campaigns, work-from-home incentives, loosely enforced NPIs) is deployed in a limited time frame. Our results show that there is an optimal time for deploying these measures, and  that doing so at this optimal time can have an important effect on the epidemic size. However, they cannot inhibit the spread of the disease (make the basic reproduction number $R_0$ smaller than $1.0$), which is in accordance with related results in the literature \cite{kruse_optimal_2020, caley_quantifying_2007, hollingsworth_mitigation_2011}.  Our results are consistent with other studies on optimal-control frameworks \cite{ketcheson_optimal_2021, balderrama_optimal_2022, kruse_optimal_2020, atias_optimal_2025}, which also find that the optimal intervention is delayed rather than immediate, and that optimality is tied to the avoidance of a secondary outbreak upon release (i.e., to keeping the effective reproduction number at or below unity when measures are lifted). This echoes the broader insight from the behavioural-epidemiology literature that spontaneous or information-driven responses can generate multiple epidemic waves \cite{poletti_spontaneous_2009, perra_towards_2011, giambiagi_ferrari_coupling_2021, mahmud_adaptive_2025, glaubitz_oscillatory_2020, epstein_coupled_2008, morsky_impact_2023, pedro_conditions_2020} and that the timing and intensity of such responses critically shape the final attack rate \cite{morris_optimal_2021, buonomo_effects_2020, godara_control_2021}. 

However, several differences arise from the distinct control mechanism considered in our study. In \cite{ketcheson_optimal_2021, balderrama_optimal_2022, balderrama_optimal_2024, morris_optimal_2021} the control acts as an instantaneous reduction of $R_0$, potentially to zero, and the optimal policy is rigorously proven to be bang-bang, i.e., $R_0$ is abruptly reduced only once and remains in place for the maximum allowed duration $\tau$, after which it takes the non-intervention value $\beta/\gamma$. In our SIRC model, confinement is mediated by a transition rate into an explicit compartment from which individuals return at a rate $\omega$; consequently, the effective reproduction number $R_{\mbox{\tiny eff}}$ decreases smoothly instead of sharply, and never reaches zero during the intervention. Furthermore, for sufficiently large confinement strengths $\alpha$ or $\eta$, the optimal start time $t^*_{\mbox{\tiny ini}}$ increases with the intervention duration $\tau$, in contrast with the regime in \cite{balderrama_optimal_2022}, where $t^*_{\mbox{\tiny ini}}$ decreases with $\tau$. For the sake of simplicity, we do not derive the optimality of bang-bang measures but rather choose to impose the control over a time span $\tau$ as a single, uninterrupted intervention. Nevertheless, we also performed an exploratory analysis on the optimality of splitting  the maximum intervention time $\tau$ into two separate intervals (see Supplementary Sec. S4). This  analysis suggests the existence of optimal solutions by splitting the intervention in two, but with a marginal improvement with respect to the optimal single-interval intervention. Moreover, the cases in which splitting the intervention leads to better results are restricted to very particular combinations of parameters. This suggests that choosing an appropriate split for $\tau$ is unlikely to be feasible in the case of an ongoing epidemic and, in the best-case scenario, would only lead to a marginal improvement on its final size. Nevertheless, implementing analytical methods from optimal control theory could eventually make it possible to identify optimal strategies involving multiple interventions over several disjoint time intervals \cite{Bliman_2026}.

A further consequence of the rate-based confinement mechanism is the highly non-monotonic landscape of suboptimal interventions, particularly in the prevalence-driven model. Early interventions ($t_{\mbox{\tiny ini}} < t^*_{\mbox{\tiny ini}}$) give rise to extended plateaus in $\rho^\infty_r$ as a function of $t_{\mbox{\tiny ini}}$, within which increasing the campaign strength $\eta$ yields marginal benefit or can even increase the final epidemic size, while in the constant-rate ($\alpha$) model, the range of $t_{\mbox{\tiny ini}}$ values yielding a meaningful reduction in $\rho^\infty_r$ is shifted as $\alpha$ increases. The plateau arises because a strong, early prevalence-driven campaign confines a large mass of susceptibles that later return to the susceptible state, fuelling a secondary wave and partially or fully compensating the reduction of the first wave. This is qualitatively related to the multiple-outbreak phenomenology arising from spontaneous behavioural responses previously shown in the literature \cite{poletti_spontaneous_2009, perra_towards_2011,weitz_awareness-driven_2020}, where the interplay between behavioural switching and susceptible depletion generates sequences of epidemic waves within a single outbreak. Similarly, \cite{kruse_optimal_2020} finds that suboptimally early social distancing can increase fatalities by preventing the build-up of herd immunity.

We note a tension inherent to the objective of minimising the final epidemic size: since $t^*_{\mbox{\tiny ini}}$ occurs close to the peak of infections, an intervention optimally timed to minimise $\rho^\infty_r$ necessarily allows the infectious peak to develop almost unimpeded. This stands in contrast with control measures that seek other objectives \cite{morris_optimal_2021, godara_control_2021, balderrama_optimal_2024},  for example showing that the cost-minimising strategy under a hospital-capacity constraint is to maintain $R_{\mbox{\tiny eff}} = 1$ throughout the mitigation phase, thereby flattening the curve at the expense of a much longer intervention duration \cite{godara_control_2021}. This inherent tension in control policies has been previously pointed out \cite{hollingsworth_mitigation_2011, rozan_analysis_2026}. For policymakers operating under uncertainty in disease parameters and real-time case reporting, the narrowness of the optimal window in our model (and the fact that it coincides with the most stressful period for health systems) suggests that purely prevalence-triggered soft NPIs may be difficult to time optimally in practice \cite{morris_optimal_2021}. Hybrid strategies combining early mild measures with a prevalence-triggered campaign could offer a more robust compromise between peak suppression and final-size reduction, although a formal treatment of such combined objectives lies beyond the scope of the present work.

Several extensions of this analysis suggest themselves as natural directions for future research. First, the confinement rate $\Gamma_{s\to c}$ is here driven exclusively by global prevalence information, and does not incorporate peer-to-peer social contagion of the confinement behaviour itself. In reality, the decision to isolate is influenced not only by official campaigns but also by the observed behaviour of acquaintances and social contacts, a mechanism captured by imitation dynamics~\cite{poletti_spontaneous_2009, poletti_risk_2012, glaubitz_oscillatory_2020}, belief-based fear propagation~\cite{perra_towards_2011, wang_impact_2019}, or continuous opinion formation~\cite{giambiagi_ferrari_coupling_2021}. Introducing a local, contact-mediated component to $\Gamma_{s\to c}$ would couple the confinement dynamics to the underlying social structure and could qualitatively alter both the rebound mechanism and the optimal timing of interventions. Second, the model assumes homogeneous mixing and a mean-field description of contacts. Heterogeneous contact networks are known to modify epidemic thresholds and the effectiveness of behavioural responses~\cite{funk_spread_2009, velasquez-rojas_interacting_2017, zuzek_epidemic_2015, wang_impact_2019}, and their interplay with rate-based confinement remains unexplored. Third, the constant return rate $\omega$ implies a memoryless, exponentially distributed confinement duration, which constitutes a rudimentary approximation of pandemic fatigue. Models with distributed delays or time-dependent return rates~\cite{weitz_awareness-driven_2020, mahmud_adaptive_2025} could capture the gradual erosion of adherence observed empirically~\cite{who_pandemic_fatigue_2020}. Finally, the parametrisation of the confinement amplitudes $\alpha$, $\eta$ and the return rate $\omega$ with empirical data on actual compliance behaviour remains an open challenge \cite{funk_nine_2015} that would strengthen the predictive power of the model.

We analysed one of the simplest possible behavioural-disease models, and studied the optimal timing of a finite intervention consisting of voluntary or softly enforced NPIs. Our results suggest that these types of interventions can have important effects on the final epidemic size, although there is a trade-off with respect to the size of the prevalence peak. Moreover, we found that the effects of suboptimally timed interventions are non-monotonic with respect to the intervention strength. Altogether, this shows that when confinement or compliance is built up (and fades) gradually (rather than epidemiological parameters shifting instantaneously), the behaviour of the finite interventions exhibits qualitative differences, suggesting that both their dynamics and control need to be understood on their own terms.
\section*{Funding}
Felipe Maresca Urioste was funded by Agencia Nacional de Investigación e Innovación (POS\_NAC\_2024\_1\_183308).

\section*{Acknowledgements}
Felipe Maresca Urioste would like to thank the Ruben Budelli Wing of the Faculty of Sciences for fruitful discussions and computational resources, and acknowledges support from the Programa de Desarrollo de las Ciencias Básicas (PEDECIBA).
\section*{Code availability}
Code and data supporting this study are openly available at \url{https://github.com/FelipeMaresca/SIRC_Manuscript_reproducible_code}.

\printbibliography

\end{document}